# Human vs. AI: Do Automated Audio Aesthetic Scores By Meta Audiobox Overlap with Human Perceived Music Complexity? A Study of Popular Drum Patterns

Jakub F. Juranek

Polish Academy of Sciences

jakub.juranek@sd.psych.pan.pl

## Abstract

Aesthetic judgment of music is increasingly subjected to ever more sophisticated attempts at automation and algorithmic assessment. An important question is whether current solutions in this domain mirror the perceptual dimensions that shape the impressions of human listeners. In this paper, we test the four Music Aesthetic Scores (Production Quality, Production Complexity, Content Enjoyment, Content Usefulness; AES) produced by Audiobox Aesthetics model from Meta on the first set of naturalistic music stimuli with available perceived complexity estimates, comparing the model assessments of the 40 popular-music drum patterns of the Lucerne Drum Patterns (LDP) set with their original human-rated complexity judgements obtained by experiment with 220 participants (Senn et al., 2023). In addition we determine which features of the tracks influence mostly the human and model judgements, and test if the results hold across audio file formats (MP3 and WAV). The AES Production Complexity score shared a weak and non-significant rank correlation ($\rho = +0.29$, $p = .072$, 95% CI $[-.03, +.55]$) with human complexity judgement. A Spearman correlation matrix between 15 acoustic features of the patterns and the five evaluation metrics (one human, four machine) showed that Audiobox’s Production Complexity tracked the raw number and density of note onsets (in particular the total number of onsets, $\rho = +.59$), and not the syncopation indices, the revised syncopation index, or Kolmogorov complexity, which are the features that most strongly influence human judgments (revised syncopation index $\rho = +.76$, Kolmogorov complexity $\rho = +.75$, syncopation index $\rho = +.69$, while onset count $\rho = +.62$). A Random Forest regression revealed that human perceived complexity is driven primarily by syncopation, while Audiobox Production Complexity is driven predominantly by raw onset count. The two judgement scores are therefore most sensitive to partly different sets of features: listeners respond to syncopation and to event density, whereas the model responds mainly to the latter. The model is insensitive to the syncopation that defines the groove of a drum pattern, but sensitive to its raw busyness. These findings show the possible improvements that can be added to the future model-based assessment tools like Audiobox, in the form of inclusion of separate complexity score dimension for music, based on either human-generated judgement data, or more economically through taking into account and aggregation of the calculable underlying features that are most important foundations of human music complexity judgements (syncopation etc.). Additionally, this work serves as an instructive case for researchers who wish to use Audiobox Aesthetics or comparable contemporary automated aesthetic predictors, as simple substitute for human audio complexity judgments.

# 1. Introduction

The benefits of automated assessment of aesthetic quality of music (and other creative media, including images, videos, and text e.g. Cao et al., 2026; Jiang et al., 2026; Jiang et al., 2025) without involving human participation, have led to the development of increasingly sophisticated models designed for this purpose (Ma et al. 2026). A prominent example in the domain of audio is Meta’s Audiobox Aesthetics (Tjandra et al., 2025), a no-reference, per-item predictor that decomposes aesthetic quality into four axes: Production Quality (PQ), Production Complexity (PC), Content Enjoyment (CE), and Content Usefulness (CU). The system was trained on roughly 97,000 annotated audio clips drawn from speech, music, and general sound and is marketed as a scalable substitute for human mean opinion scores (MOS) in tasks such as data filtering, pseudo-labelling large corpora, and the evaluation of generative audio models. Variants of the same idea — multi-axis automated aesthetic scoring — have appeared in parallel at ICASSP challenges and in dedicated song-aesthetics benchmarks (Tjandra et al., 2025; Wisnu et al., 2025; Yao et al., 2025).

The promise of the aesthetic assessment models is that they can approximate, at scale and at low, even near-zero marginal cost, the kind of nuanced perceptual judgment provided by humans, thus, for example delivering knowledge about the quality and even enjoyment potential of given audio files, before they even reach human ears (as in possible use cases involving music or broader audio generating artificial intelligence). Whether they actually do so is a non-trivial empirical question. Two recent strands of work have cast doubt on it. First, comparative studies of text-to-music evaluation have shown that even widely used reference-based metrics such as the Fréchet Audio Distance correlate only weakly with human preference judgments on open-ended music generation (Vinay & Lerch, 2022; Huang et al., 2025). Second, a growing literature on the alignment of generative-music models with human preference consistently finds that automatic predictors are better at capturing the production-level qualities rather than the more subjective, music-theoretical ones (Herremans & Roy 2026; Huang et al., 2025; Zhang et al., 2025).

A particularly clear and promising test case for the domain may be a study in comparison of the rhythmic complexity in popular music drum patterns. The perceptual literature has converged, over more than four decades, on the idea that human judgments of rhythmic difficulty and of the sensation of groove are governed not by the number of notes played but by the arrangement of those notes against an inferred metrical grid (Longuet-Higgins & Lee, 1984; Fitch & Rosenfeld, 2007; Witek et al., 2014; Vuust & Witek, 2014; Hoesl & Senn, 2018). Syncopation — a note that falls on a metrically weak position and is followed by a rest on a stronger one — is the single most predictive feature, and the inverted-U relationship between syncopation and groove has been replicated across paradigms, instruments, and musical training levels (Sioros et al., 2014; Witek et al., 2014; Matthews et al., 2019; Stupacher et al., 2022). Microtiming deviations, by contrast, have a much smaller and more inconsistent effect on perceived complexity (Butterfield, 2010; Davies et al., 2013; Madison & Sioros, 2014; Kilchenmann & Senn, 2015).

We therefore treat perceived rhythmic complexity of drum patterns as a calibration target: a perceptual dimension that is well defined, empirically grounded, and known to be governed by a small set of theoretically motivated acoustic features. The recent release of the Lucerne Drum Patterns (LDP) stimulus set (Senn et al., 2023) makes such a calibration possible. The LDP is a set of 40 naturalistic drum patterns from Western popular music, each accompanied by a Bradley–Terry complexity score ($\beta$; Bradley & Terry, 1952; Senn et al., 2023) of perceived complexity estimated from 4,400 pairwise comparisons by 220 listeners, together with 15 objective acoustic features including two syncopation indices, Kolmogorov complexity, microtiming variability, tempo, and onset counts per instrument. To our knowledge, it is currently the only naturalistic drum-pattern stimulus set for which a credible, large-sample human perceived-complexity score is publicly available (Senn et al., 2023).

## 2. Related work

The study of perceived complexity in rhythm goes back to Longuet-Higgins and Lee (1984), who proposed a formal weight-based model of syncopation in monophonic lines. Fitch and Rosenfeld (2007) showed that this model tracks listeners’ subjective reports of syncopation and that highly syncopated patterns are systematically harder to reproduce, recall, and tap along to. Subsequent work by Witek et al. (2014) and Sioros et al. (2014) established, in two independent paradigms, an inverted-U relationship between syncopation and the sensation of groove in listeners, with moderate syncopation eliciting the strongest urge to move and the most pleasure. Matthews et al. (2019) and Stupacher et al. (2022) replicated this pattern across training levels and stimulus sets, and showed that musicians exhibit a more pronounced inverted U. Predictive coding accounts attribute the inverted U to the trade-off between prediction error and prediction certainty: too little syncopation generates no prediction error, too much breaks the meter (Vuust & Witek, 2014; Koelsch et al., 2019).

The Senn et al. (2023) LDP stimulus set, the empirical ground truth of the present paper, was built precisely to formalise this literature. Using an incomplete pairwise-comparison design with 220 listeners, the authors estimated a Bradley–Terry $\beta$ score for each of 40 naturalistic drum patterns and showed that four objective measures were associated positively with perceived complexity: the Revised Syncopation Index, Kolmogorov complexity in the sense of Dakos and Soler-Toscano (2017), the Syncopation Index and the total number of onsets, whereas microtiming variability was not. Senn et al. (2023) conclude that perceived complexity of drum patterns is primarily a function of syncopation rather than of event density, an empirical claim that we will treat as the working hypothesis of the present paper.

The dominant approach to automated music evaluation has historically been the Mean Opinion Score (MOS), aggregated over a small panel of listeners and used to validate speech-enhancement and source-separation systems. Emiya et al. (2012) showed that even widely used objective signal-based metrics such as SDR correlate only moderately with subjective quality ratings for music source separation, with the best correlation around $r = .50$. More recent work on text-to-music generation has converged on the same conclusion: the Fréchet Audio Distance (FAD), the de facto standard for evaluating generative music models, correlates only weakly with human preference (Vinay & Lerch, 2022), and several new metrics have been proposed to close the gap, including the MAUVE Audio Divergence (Huang et al., 2025).

Meta Audiobox Aesthetics (Tjandra et al., 2025) is one of the most prominent large-scale recent proposals in this tradition, trained on roughly 97,000 annotated clips across speech, music, and general sound. Rather than producing a single MOS, it decomposes aesthetic judgment into four axes (PQ, PC, CE, CU) and trains a separate predictor on each. Tjandra et al. (2025) report utterance-level correlations with human annotations roughly in the $r \approx .57–.90$ range across speech, sound, and music benchmarks depending on the axis and dataset, and show that the four axes are useful for filtering and pseudo-labelling in audio and music generation. What Tjandra et al. (2025) do not investigate, and what the present paper is interested in, is what those four axes actually measure in a domain where a credible, well-established human benchmark. We take that benchmark to be the LDP set and treat Audiobox as a strong representative of the class of no-reference foundation-model aesthetic predictors.

In this paper, we apply the Meta Audiobox Aesthetics predictor to the 40 LDP stimuli (in both the original MP3 and WAV rendition) and ask a question: do any of the four machine-aesthetic axes recover the same construct that human listeners retrieve when judging the perceived complexity of these patterns? Concretely, we (i) verify that the predictor’s output is robust across audio formats, (ii) measure the rank correspondence between human and machine scores, (iii) compute a full Spearman correlation matrix between the 15 published LDP features and the five evaluation metrics (one human, four machine), and (iv) evaluate two parallel Random Forest regressors, separating rhythmic-structural features from acoustic control variables, to compare the determinants of human versus Audiobox complexity judgments.

## 3. Method

### 3.1. Stimulus set

The 40 stimuli were taken from version 4 of the Lucerne Drum Patterns (LDP) stimulus set, hosted on Zenodo (record 10728042; Senn et al., 2023). The LDP is a curated subset of the larger Lucerne Groove Research Library of 250+ drum patterns from Western popular music, restricted to common time (4/4) and to patterns that use only the bass drum, the snare drum, and one or more cymbals. The 40 patterns were selected to span the complexity range of the parent corpus; the full details of the selection procedure and the pairwise-comparison listening experiment are reported by Senn et al. (2023). Each pattern was reconstructed from a careful transcription of the original commercial recording and rendered with a fixed set of drum samples, so that any between-stimulus differences in perceived complexity cannot be attributed to timbral variation. The LDP distribution includes, for each stimulus, the audio file in MP3 format, the Bradley–Terry $\beta$ estimate of perceived complexity, and 15 objective acoustic features (see Table 1).

### 3.2. Aesthetic evaluation

We evaluated the 40 LDP stimuli with the public PyPI release of the Audiobox Aesthetics predictor (audiobox_aesthetics, version 0.0.4; Tjandra et al., 2025), using its default checkpoint and no fine-tuning. The predictor produces, for each input clip, four real-valued scores on a 1–10 scale: Production Quality (PQ), Production Complexity (PC), Content Enjoyment (CE), and Content Usefulness (CU). For each stimulus we ran the predictor twice, once on the original MP3 file and once on a 16-bit / 44.1 kHz WAV rendition decoded from the same MP3 with ffmpeg (pcm_s16le codec); because the source files are already sampled at 44.1 kHz, the WAV rendition carries no information beyond the decoded MP3 stream, and the comparison therefore isolates decoder-level numerical variation. The full inference pass over the 40 stimuli (80 inferences in total) took approximately 14 s on a single L4 GPU, i.e. about 0.17 s per inference, or 0.35 s per stimulus including both renditions.

### 3.3. Statistical analysis

The complete analysis was carried out in Python (pandas 2.2.3, NumPy 2.4.6, SciPy 1.16.3, scikit-learn 1.6.1, PyTorch 2.14.1) and is fully reproducible from the analysis notebook released alongside this paper. The following four analyses were performed: (1) a paired-samples t-test on each of the four AES axes, comparing the MP3 and WAV scores across the 40 stimuli, as a pipeline sanity check of decoder-level numerical variation (with Bonferroni correction for the four simultaneous tests); (2) a Spearman rank correlation between the human Bradley–Terry $\beta$ and the Audiobox Production Complexity score (WAV), as a global test of rank-level correspondence; (3) a Spearman correlation matrix between each of 15 LDP features and each of five evaluation metrics (Perceived Complexity, PC, PQ, CE, CU), with pairwise deletion to retain as many stimuli as possible per cell (all cells use $N = 40$); and (4) two parallel Random Forest regressors (n_estimators = 200), one predicting the human Bradley–Terry $\beta$ score and the other predicting the Audiobox PC score, evaluated on a refined set of 11 predictors partitioned into two theoretical groups (a set that contains exactly redundant variables: NumberOfOnsets is the sum of the three instrument-wise onset counts, FinalTempoBPM equals InitialTempoBPM plus TempoDriftBPM, and AbsoluteTempoDriftBPM is the absolute value of TempoDriftBPM, so that the 11 predictors span only nine independent dimensions): Rhythmic & Structural Features (OnsetsBassDrum, OnsetsSnareDrum, OnsetsCymbals, NumberOfOnsets, and RevisedSyncopationIndex, excluding the collinear original SyncopationIndex) and Acoustic & Control Variables (Duration, LoudnessRMS, InitialTempoBPM, FinalTempoBPM, TempoDriftBPM, and AbsoluteTempoDriftBPM). Rather than relying on in-sample Mean Decrease in Impurity (MDI), which can be biased toward continuous high-cardinality predictors in small samples, we computed out-of-sample permutation importance ($\Delta R^2 \pm SD$) across repeated 5-fold cross-validation (5 folds × 20 repeats = 100 splits, 10 permutation repeats per fold), alongside out-of-bag (OOB $R^2$) and cross-validated (CV $R^2$) explanatory power. The Random Forest model was preferred over a linear model because it makes no assumptions about the shape of the feature–target relationship; for reference, an ordinary least squares regression on the same 11 predictors was fitted as well, and single-predictor models for the four objective complexity measures of Senn et al. (2023) serve as benchmarks, while repeated out-of-sample permutation provides an out-of-sample estimate of each feature's predictive contribution. Because permutation importance is shared among correlated or redundant predictors, the ranking is interpreted at the level of the two feature groups rather than of individual columns, and the reported ± SD is the dispersion across the 100 cross-validation splits rather than a confidence interval.

### 3.4. Features

Table 1 lists the 15 acoustic features distributed with the LDP set, grouped by the aspect of drum-pattern structure they capture. All features are computed by the LDP authors from the transcribed MIDI and from the audio file itself and are documented in detail in Senn et al. (2023).

| Feature | Description |
| --- | --- |
| OnsetsBassDrum | Number of bass-drum onsets in the pattern. |
| OnsetsSnareDrum | Number of snare-drum onsets in the pattern. |
| OnsetsCymbals | Number of cymbal onsets in the pattern. |
| NumberOfOnsets | Total number of note onsets across all instruments. |
| SyncopationIndex | Original syncopation index of Hoesl and Senn (2018) for bass-drum and snare-drum voices. |
| RevisedSyncopationIndex | Revised syncopation index in the formalisation of Witek et al. (2014) by Hoesl and Senn (2018). |
| KolmogorovComplexity | Approximation of Kolmogorov complexity computed with the block decomposition method (BDM; Dakos and Soler-Toscano, 2017), as distributed with the LDP stimulus set. |
| InitialTempoBPM | Tempo in BPM at the start of the clip. |
| FinalTempoBPM | Tempo in BPM at the end of the clip. |
| TempoDriftBPM | Signed difference FinalTempoBPM – InitialTempoBPM. |
| AbsoluteTempoDriftBPM | Absolute value of TempoDriftBPM. |
| Duration | Duration of the clip in seconds. |
| MicrotimingSecondsSD | Standard deviation of microtiming deviations, in seconds. |
| MicrotimingBeatsSD | Standard deviation of microtiming deviations, expressed in beat units. |
| LoudnessRMS | Loudness of the clip in dB RMS. |

Table 1. The 15 acoustic features distributed with the LDP stimulus set.

# 4. Results

## 4.1. Format sensitivity of the Audiobox predictor

As a precondition, we tested whether the Audiobox predictor is robust to file format of the stimuli. Table 2 reports the mean difference between the MP3 and WAV scores on each of the four axes, with paired-samples t-tests on the 40 stimuli. Three of the four axes — Production Complexity, Production Quality, and Content Usefulness — did not differ significantly between the two formats (all $p > .13$). The Content Enjoyment axis, by contrast, showed a small but nominally significant increase of about 0.0008 in the WAV condition ($t(39) = 2.37$, $p = .023$); with four simultaneous tests this difference does not survive a Bonferroni correction ($\alpha = .0125$), and its magnitude — in the fourth decimal place of a 1–10 scale — is of no practical consequence. Because the WAV files are decoded from the same MP3 streams and carry no additional information, these differences reflect decoder-level numerical variation rather than a genuine sensitivity to file format, and the check is therefore best read as a pipeline sanity check rather than as a test of format robustness. We report the WAV-based scores throughout the rest of the paper; the corresponding analysis of the MP3 renditions gives the same picture (Spearman $\rho = +0.29$ between human complexity and PC, $p = .075$, and an identical pattern of feature correlations), so that the reported results are robust to the rendition format.

| Audiobox axis | Mean diff. (WAV – MP3) | t(39) | p | Sig. |
| --- | --- | --- | --- | --- |
| Production Complexity (PC) | +0.00042 | +1.47 | .149 | n.s. |
| Production Quality (PQ) | +0.00047 | +1.51 | .139 | n.s. |
| Content Enjoyment (CE) | +0.00081 | +2.37 | .023 | * |
| Content Usefulness (CU) | +0.00023 | +1.46 | .153 | n.s. |

Table 2. Format sensitivity of the four Audiobox axes. Mean differences are computed across 40 stimuli. * $p < .05$, ** $p < .01$, *** $p < .001$.

## 4.2. Global correspondence between human and machine scores

The Spearman rank correlation between the human Bradley–Terry $\beta$ perceived-complexity scores and the Audiobox Production Complexity scores on the WAV stimuli was $\rho = +0.29$, $p = .072$, $n = 40$ (95% CI $[-.03, +.55]$, Fisher z). The correlation is in the expected direction but does not reach the conventional $p < .05$ threshold for statistical significance, and the confidence interval is wide enough to include moderate correspondences (up to $\rho \approx .55$). The squared correlation is approximately 0.08, considerably below the $R^2 = .56$ that Senn et al. (2023) report for the Revised Syncopation Index in a single-predictor linear regression; the two quantities are not strictly comparable (a squared rank correlation versus an OLS coefficient of determination), but the contrast in magnitude is clear. The Audiobox predictor therefore captures only a small, marginally non-significant share of the inter-stimulus variance that human listeners use when judging the perceived complexity of the investigated drum patterns. With $n = 40$ this study can detect only $|\rho| \gtrsim .43$ at 80% power ($\alpha = .05$), so the result is a failure to detect a correspondence rather than a demonstration of its absence.

## 4.3. Acoustic determinants of the five evaluation metrics

To see what the human and Audiobox evaluators are actually listening to, we computed the Spearman correlation matrix (Figure 1) between the 15 LDP features and the five evaluation metrics. The pattern is prominent. The Audiobox axes are governed almost entirely by onset counts: Production Complexity correlates with NumberOfOnsets ($\rho = +0.59$, $p < .001$), with OnsetsBassDrum ($\rho = +0.48$, $p < .01$) and with OnsetsCymbals ($\rho = +0.44$, $p < .01$); the two Content axes correlate with NumberOfOnsets at $\rho = +0.43$ and $+0.42$ (both $p < .01$), and Content Usefulness additionally shows a negative correlation with Duration ($\rho = –0.40$, $p < .05$). The syncopation family of features (SyncopationIndex, RevisedSyncopationIndex, KolmogorovComplexity) does not reach the conventional significance threshold with any of the four Audiobox axes; the largest absolute correlation is $|\rho| = .25$ (Production Quality × RevisedSyncopationIndex), and none of these cells is significant. No tempo or tempo-drift feature reaches significance on any of the machine axes ($|\rho| \leq .23$ for tempo and $|\rho| \leq .14$ for tempo drift), and Production Quality is not significantly related to any of the 15 features at all.

The human Bradley–Terry $\beta$ follows a different pattern. It correlates strongly and significantly with the Revised Syncopation Index ($\rho = +0.76$, $p < .001$), Kolmogorov complexity ($\rho = +0.75$, $p < .001$) and the Syncopation Index ($\rho = +0.69$, $p < .001$), reproducing the pattern reported by Senn et al. (2023) on the same 40 patterns (their Pearson values: $r = .748$, $.736$ and $.701$). It also correlates with the number of onsets ($\rho = +0.62$, $p < .001$) and, more weakly, with the bass-drum and snare-drum onset counts ($\rho = +0.41$ and $+0.53$); the human judgement is thus sensitive to both metrical arrangement and event density, but the syncopation family is the stronger predictor. The microtiming variables are only weakly related to the human score (MicrotimingBeatsSD $\rho = +0.33$, $p < .05$; MicrotimingSecondsSD $\rho = +0.31$, $p = .054$) and are not significantly related to any Audiobox axis ($|\rho| \leq .29$), in line with the broader finding that small timing deviations have a much smaller effect on perceived complexity than the arrangement of notes against the meter (Butterfield, 2010; Kilchenmann & Senn, 2015; Madison & Sioros, 2014).

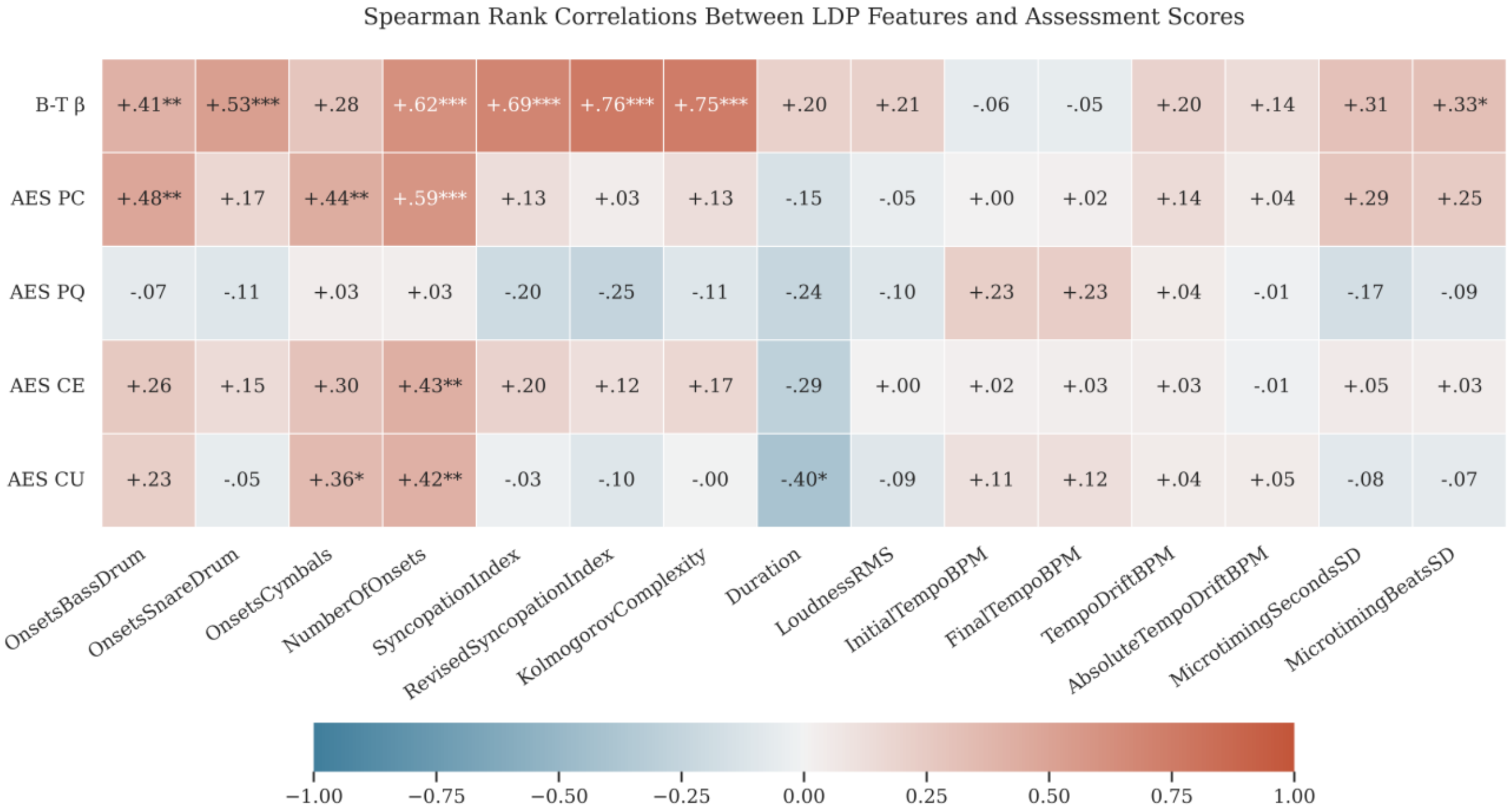

Figure 1. Correlation matrix of assessment ratings and acoustic features. Cells show Spearman rank correlations between the 15 LDP features and five evaluation metrics: human Bradley-Terry perceived complexity (B-T $\beta$), Audiobox Production Complexity (AES PC), Production Quality (AES PQ), Content Enjoyment (AES CE), and Content Usefulness (AES CU). The colour scale is symmetric around zero ($N = 40$). Asterisks indicate significance levels (* $p < .05$, ** $p < .01$, *** $p < .001$).

## 4.4. Feature importance: human benchmark vs. Audiobox

Figure 2 reports the out-of-sample permutation importance ($\Delta R^2 \pm$ SD across repeated 5-fold cross-validation) for the 11 acoustic predictors, partitioned into rhythmic-structural features and acoustic control variables and ordered by importance in the human model. Two key findings emerge. First, overall out-of-sample predictability is substantially higher for human Perceived Complexity (OOB $R^2 = 0.58$, CV $R^2 = 0.42 \pm 0.52$) than for Audiobox Production Complexity (OOB $R^2 = 0.34$, CV $R^2 = -0.02 \pm 0.92$), with the wide fold-to-fold variance reflecting the modest sample size ($N = 40$; 8 held-out stimuli per test fold). Second, the ranking and nature of informative predictors differ clearly across the two models. For the human Bradley–Terry $\beta$, RevisedSyncopationIndex is by far the dominant predictor ($\Delta R^2 = +0.59 \pm 0.24$), followed by NumberOfOnsets ($\Delta R^2 = +0.18 \pm 0.20$), whereas all remaining rhythmic features and all six acoustic control variables cluster tightly around zero ($\Delta R^2 \leq +0.04$; Duration is slightly negative at $-0.02 \pm 0.04$, indicating no out-of-sample predictive gain); given the redundancy among the predictors described in Section 3.3, and the overlapping standard deviations, this contrast should be read at the level of the two feature groups rather than of individual columns.

For Audiobox Production Complexity, by contrast, NumberOfOnsets is the only predictor whose importance clearly exceeds zero once the across-split dispersion is taken into account ($\Delta R^2 = +0.32 \pm 0.26$), while OnsetsBassDrum reaches a comparable magnitude ($+0.06 \pm 0.11$) and RevisedSyncopationIndex drops close to zero ($\Delta R^2 = +0.07 \pm 0.11$) and every acoustic control variable remains negligible ($|\Delta R^2| \leq 0.03$). Thus, neither human listeners nor the Audiobox model are driven by simple acoustic artifacts such as clip duration, RMS loudness, or tempo drift; rather, humans respond primarily to syncopation, whereas Audiobox responds predominantly to raw event density. As a linear reference point, an ordinary least squares regression on the same 11 predictors reaches CV $R^2 = 0.36 \pm 0.55$, and single-predictor models on the Revised Syncopation Index, Kolmogorov complexity, the Syncopation Index and the total onset count yield CV $R^2$ = 0.32, 0.31, 0.23 and 0.07 respectively, confirming that the human benchmark is carried by syncopation rather than by event density.

## 5. Discussion

The most direct interpretation of the present results is that Meta Audiobox Aesthetics, in its current release, does not operationalise rhythmic complexity in the same way that human listeners do. The Audiobox Production Complexity axis is, in effect, a measure of how busy a clip sounds in terms of total onset count. The human Bradley–Terry $\beta$ is, by contrast, a measure of how a clip’s notes are arranged against an inferred metrical grid, with the Revised Syncopation Index as its single most informative predictor. The two evaluations are therefore sensitive to largely different aspects of the same audio: listeners respond to metrical arrangement and to event density, whereas the model responds predominantly to event density. Notably, neither is driven by acoustic control variables such as duration, loudness, or tempo drift.

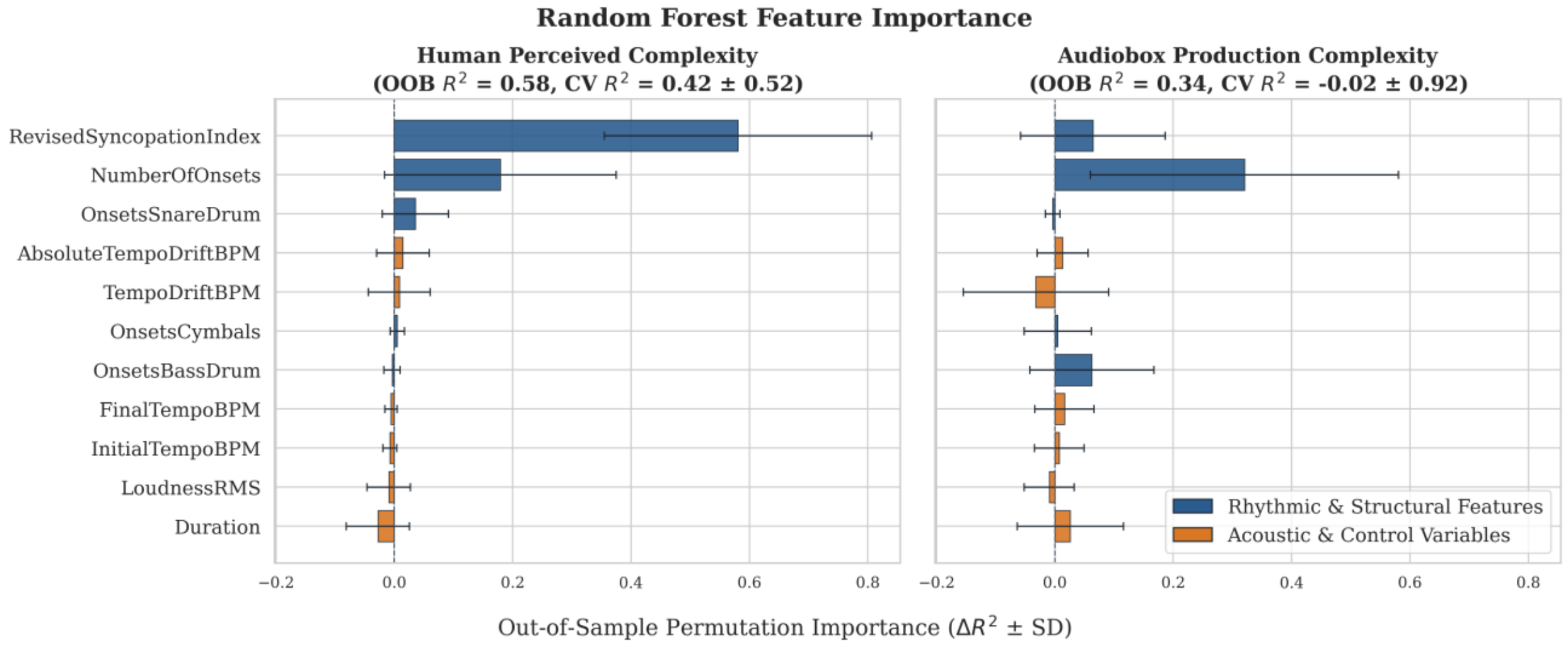

Figure 2. Random Forest permutation feature importance for human Bradley-Terry perceived complexity (B-T $\beta$) and Audiobox Production Complexity (AES PC). Bars represent mean out-of-sample permutation importance ($\Delta R^2$) and error bars indicate ±1 SD across 5-fold cross-validation repeated 20 times. Features are ordered by importance for Human B-T $\beta$. Blue bars denote rhythmic and structural features, whereas orange bars denote acoustic and control variables. OOB and cross-validated $R^2$ values are reported above each panel.

From the perspective of music cognition, this divergence is informative. The predictive-coding account of rhythm perception holds that the sensation of groove is driven by the interaction between an internal metrical model and the sensory input, and that listeners experience groove most strongly when this interaction produces a moderate level of prediction error (Vuust & Witek, 2014; Koelsch et al., 2019; Stupacher et al., 2022). Syncopation, in this view, is the proximate perceptual mechanism by which a rhythm violates metrical expectation without breaking the meter. The present results suggest that the Audiobox predictor is, in this sense, deaf to the meter: it does not distinguish a heavily syncopated funk beat from a maximally busy but metrical four-on-the-floor, because on these stimuli it responds to how many onsets a pattern contains and hardly to how they are arranged against an inferred metrical grid. What it hears instead is a higher onset count, and a higher onset count is what it reports.

A second, more cautionary implication concerns the two Content axes. Both Content Enjoyment and Content Usefulness are positively correlated with NumberOfOnsets ($\rho = +0.43$ and $+0.42$), and Content Usefulness is negatively correlated with Duration ($\rho = -0.40$). The Audiobox predictor therefore appears to prefer short, dense, busy clips and to penalise longer, more spacious ones. This is, in itself, a substantive aesthetic prior: it implies that the four Audiobox axes are not dimensionally independent and that the model implicitly equates aesthetic usefulness and enjoyment with compactness. For rhythmic perception and groove, this pattern contrasts with a body of empirical work spanning several decades, which holds that human enjoyment of rhythm follows an inverted U in syncopation rather than a monotonic function in density (Witek et al., 2014; Sioros et al., 2014; Matthews et al., 2019; Stupacher et al., 2022). The risk is that researchers who use Audiobox as a proxy for human aesthetic judgment will systematically reward busy, event-dense patterns, and will not capture the preference for moderately syncopated patterns documented in the groove literature.

These results should be read alongside the broader recent literature on the limits of no-reference audio aesthetic predictors. Vinay and Lerch (2022) showed that the Fréchet Audio Distance, the de facto standard for text-to-music evaluation, correlates poorly with human preference judgments on open-ended music generation. Huang et al. (2025) and Zhang et al. (2025) showed that several new metrics (MAUVE Audio Divergence, Kernel Audio Distance) correlate better with human preference than FAD, but still only moderately so. The present results extend this concern to a domain — drum-pattern rhythmic complexity — where a strong, well-validated, publicly available human benchmark exists. They suggest that the gap between automatic predictors and human perceptual judgment is not merely a matter of training data scale, but a property of the predictor examined here, which appears to privilege event-density cues and to respond only weakly to the metrical and rhythmic ones that govern human music perception.

A practical recommendation follows. The current Audiobox predictor, and other no-reference aesthetic predictors in the same family, should be treated as informative about production quality and event density and not as a substitute for human ratings of rhythmic complexity, groove, or syncopation. Where the downstream task involves the latter, e.g. evaluating the rhythmic novelty of a generated drum pattern, or filtering a corpus by the sensation of groove it is likely to elicit, a small, well-targeted human rating study is still preferable. A more constructive direction for future work is to augment existing automated aesthetic predictors with explicit rhythm-theoretic features — the syncopation indices of Witek et al. (2014) and Hoesl and Senn (2018), the Kolmogorov complexity used here, or learned beat-tracking representations — and to evaluate the resulting models against perceptual benchmarks such as the LDP set, rather than against MOS alone. The present paper is, in part, a worked example of what such an evaluation would look like.

### 5.1. Limitations

The principal limitation of the present study is the size of the LDP set. With 40 stimuli, the Spearman rank correlations have limited power; the human–Audiobox correlation of $\rho = +0.29$ ($p = .072$) might plausibly reach conventional significance in a larger sample, and the null result should be read as a failure to detect rather than as a demonstrated absence. The 95% confidence interval for $\rho$ is $[-.03, +.55]$, and at this sample size only $|\rho| \gtrsim .43$ can be detected with 80% power, so moderate correspondences remain compatible with the data. The out-of-sample $R^2$ and permutation-importance estimates from the repeated cross-validated Random Forest models are likewise subject to substantial fold-to-fold variance at this sample size (CV $R^2 = 0.42 \pm 0.52$ for human ratings and $-0.02 \pm 0.92$ for Audiobox PC). A replication on the full Lucerne Groove Research Library of 250+ patterns is therefore an important next step. A second limitation is that the Audiobox predictor is closed-source in the sense that we cannot inspect its internal representation; the present analysis can only characterize its behavior at the level of input–output mappings. Third, the present study does not test the predictor on synthesised stimuli that hold onset count constant while varying syncopation, which would be the cleanest possible dissociation. We view this controlled experiment as an important direction for future work. Two further limitations concern the modelling choices. First, the 11 predictors contain exactly redundant variables (NumberOfOnsets, FinalTempoBPM and AbsoluteTempoDriftBPM), so permutation importance is distributed across duplicates; the importance ranking should therefore be read at the level of feature groups, and a re-specification with one representative per redundant block is desirable. Second, Kolmogorov complexity was excluded from the Random Forest models although it is among the strongest correlates of the human score ($\rho = +.75$); including it would be a natural extension of the analysis. Finally, the four Audiobox axes were developed in the context of general audio (speech, music, sound effects) and not specifically for rhythmic music; a model fine-tuned on a drum-pattern corpus might converge on more rhythmic-aware representations.

## 6. Conclusion

We have shown that the Audio Aesthetic Scores produced by Meta Audiobox Aesthetics on the 40 popular-music drum patterns of the Lucerne Drum Patterns set show only a weak, statistically non-significant rank correspondence with human Bradley–Terry perceived-complexity ratings. Both the correlation matrix and the parallel Random Forest analysis demonstrate that human and machine evaluators rely on fundamentally different acoustic cues: human listeners judge rhythmic complexity primarily through metrical syncopation, whereas Audiobox Production Complexity responds predominantly to raw onset count. In short, the model is comparatively insensitive to the syncopation that defines the groove of a drum pattern and tracks instead its surface busyness. These findings serve as a caution against treating Audiobox, or comparable no-reference aesthetic predictors, as a drop-in substitute for human judgments of musical constructs such as rhythmic complexity, groove, or syncopation.

## Data and code availability

The Lucerne Drum Patterns stimulus set is publicly available on Zenodo (record 10728042). The Meta Audiobox Aesthetics predictor is publicly available on PyPI (audiobox_aesthetics) and on the HuggingFace Hub (https://huggingface.co/facebook/audiobox-aesthetics). The complete analysis reported in this paper is released as a single executable notebook with figure source code, in the accompanying repository: https://doi.org/10.5281/zenodo.24479972.